\documentclass[twocolumn,9pt]{article} 

\usepackage[square,numbers,sort&compress,comma]{natbib}

\usepackage{amsmath}
\usepackage{amssymb}
\usepackage{caption}
\usepackage{graphicx}
\usepackage{latexsym}
\usepackage{times}
\usepackage[pagewise]{lineno}
\usepackage{hyperref}

\topmargin - 12pt 
\renewenvironment{abstract}%
              {
               \small
               {\bfseries \abstractname}
               \par
               \vspace{10pt}
              }

\renewcommand\abstractname{Abstract}

\newcommand{\nomenclature}
              [1]
              {
               \bgroup
               \flushleft
               \small\bf
               #1
               \par
               \egroup
              }

\renewcommand{\section}
              [1]
              {
               \bgroup
               \flushleft
               \small\bf
               \refstepcounter{section}
               \arabic{section}. #1
               \par
               \egroup
              }

\renewcommand{\subsection}
              [1]
              {
               \bgroup
               \flushleft
               \small\em
               \refstepcounter{subsection}
               \arabic{section}.
               \arabic{subsection}. #1
               \par
               \egroup
              }

\renewcommand{\subsubsection}
              [1]
              {
               \bgroup
               \flushleft
               \small\em
               \refstepcounter{subsubsection}
               \arabic{section}.
               \arabic{subsection}.
               \arabic{subsubsection}. #1
               \par
               \egroup
              }

  \newcommand{\acknowledgement}
              [1]
              {
               \bgroup
               \flushleft
               \small\bf
               #1
               \par
               \egroup
              }

  \newcommand{\sectionbib}
              [1]
              {
               \bgroup
               \flushleft
               \small\bf
               #1
               \par
               \egroup
              }

\begin{document}



\small
\baselineskip 10pt

\setcounter{page}{1}
\title{\LARGE \bf Flame-Wall Interaction of Lean Hydrogen Flames in Laminar Boundary Layers at Elevated Pressures}

\author{{\large Umair Ahmed$^{a,*}$, Robert Stewart Cant$^{b}$}\\[10pt]
        {\footnotesize \em $^a$School of Engineering, Newcastle University, Newcastle upon Tyne, NE1 7RU, United Kingdom}\\[-5pt]
        {\footnotesize \em $^b$Department of Engineering, University of Cambridge, Cambridge, CB2 1PZ, United Kingdom}\\[-5pt]}

\date{}  

\twocolumn[\begin{@twocolumnfalse}
\maketitle
\rule{\textwidth}{0.5pt}
\vspace{-5pt}

\begin{abstract} 
The flame-wall interaction (FWI) of thermodiffusively unstable lean hydrogen-air flames in laminar boundary layers is investigated using pointwise adaptive mesh refinement (AMR) based direct numerical simulations at an equivalence ratio of 0.4, pressures of 1--40 bar and reactant temperatures of 300--700 K. To establish the dependence of quenching characteristics on pressure and reactant temperature in the absence of intrinsic flame instabilities and boundary-layer flow, corresponding one-dimensional head-on quenching (HOQ) simulations are also performed. These simulations reveal that the minimum quenching P\'eclet number increases with pressure despite a marginal reduction in the peak normalised wall heat flux. This behaviour reflects increased flame susceptibility to wall heat losses as $\mathrm{HO_2}$ formation becomes increasingly competitive with chain branching at elevated pressures. In the 2D simulations, however, the local enhancement of flame reactivity associated with preferential diffusion counteracts this chemical weakening. Consequently, the enhancement of wall heat flux relative to 1D HOQ increases with pressure and decreases with reactant temperature. The interaction between thermodiffusively unstable flame structures and the boundary-layer flow gives rise to asymmetric cellular structures, local flow reversal and flashback. Substantial modifications of the momentum boundary layer precede appreciable wall heating. At 40 bar and 700 K, local wall heat fluxes exceed five times the corresponding 1D HOQ maximum, while wall shear stress magnitudes approach 20 times the non-reacting reference value.
\end{abstract}

\vspace{10pt}

{\bf Novelty and significance statement}

\vspace{10pt}

Flame-wall interaction (FWI) of thermodiffusively unstable lean hydrogen-air flames in laminar boundary layers is investigated, with simulations of FWI in boundary-layer flows at 40 bar reported for the first time. The novelty of this work lies in two main contributions. First, the pressure dependence of the minimum quenching P\'eclet number during one-dimensional head-on quenching at chemically inert isothermal walls is explained in terms of the competition between $\mathrm{HO_2}$ formation and chain branching, and contrasted with the enhancement of local flame reactivity due to preferential diffusion in 2D. Second, the coupled evolution of the momentum and thermal boundary layers is characterised through the conditional statistics of wall heat flux and wall shear stress, revealing substantial flame-induced modifications of the near-wall flow even before appreciable wall heating occurs. These findings have implications for modelling flame quenching and wall thermal loading in lean hydrogen combustion under conditions relevant to gas turbines.

\vspace{5pt}
\parbox{1.0\textwidth}{\footnotesize {\em Keywords:} Flame-wall interaction; Thermodiffusive instabilities; High pressure; Boundary layers; Adaptive Mesh Refinement}
\rule{\textwidth}{0.5pt}
*Corresponding author.
\vspace{5pt}
\end{@twocolumnfalse}] 

\section{Introduction\label{sec:introduction}} \addvspace{8pt}
Lean hydrogen combustion offers considerable potential for low emissions but is prone to intrinsic flame instabilities \cite{Berger2022}. Despite the importance of confinement and boundary layers in practical combustors, most studies of these instabilities have focused on freely propagating flames. Flame-wall interaction (FWI) occurs in spark-ignition engines, gas turbines and micro-combustors, yet its underlying physics remains incompletely understood. Wall heat losses modify combustion and may lead to flame quenching, while the flame itself alters the near-wall flow field and wall thermal loading \cite{Clendening1981,Ezekoye1992,Popp1997a,Alshaalan2002,Al-shaalan1998}.

Laminar FWI in premixed combustion has been investigated extensively through numerical \cite{Wichman1995,Popp1997a} and experimental studies \cite{Clendening1981,Vosen1985,Jarosinski1986,Huang1988,Ezekoye1992}. Studies of FWI involving hydrogen and hydrogen-blended flames in boundary-layer flows have focused on near-stoichiometric or fuel-rich conditions \cite{Gruber2010a,Ghai2023}, while boundary-layer flashback has been investigated for hydrogen-rich flames \cite{Gruber2012,Gruber2018,Kitano2015,Ahmed2019c,Ahmed2020a,Ahmed2023,Bailey2021} and, more recently, lean hydrogen flames at 20 bar \cite{Lin2026}. Schneider et al.~\cite{Schneider2025,Schneider2025a} investigated thermodiffusively unstable lean hydrogen-air flames undergoing two-dimensional head-on quenching in the absence of imposed boundary-layer flow. The increased wall heat fluxes and reduced quenching distances were attributed primarily to enhanced local flame reactivity arising from differential and preferential diffusion rather than kinematic effects. The influence of thermodiffusive instabilities on quenching was found to intensify with increasing pressure and decreasing equivalence ratio and reactant temperature, whereas the effects of hydrodynamic instabilities were negligible. However, the influence of boundary-layer development and convective transport on the quenching of thermodiffusively unstable flames remains unclear. The present work addresses this question for lean hydrogen-air flames at $\phi=0.4$ and pressures of 1--40 bar, encompassing gas turbine relevant conditions, while accounting for laminar momentum and thermal boundary-layer development and convective transport away from the wall.


\section{Numerical Simulations} \addvspace{8pt}
The DNS code HAMISH \cite{Cant2022}, used for this work, solves the fully compressible conservation equations for mass, momentum, energy and chemical species on a Cartesian mesh with unstructured pointwise adaptive mesh refinement (AMR). Spatial discretisation employs a conservative finite-volume formulation with fourth-order polynomial reconstruction, Gaussian quadrature for flux integration and a linearised Riemann solver for convective fluxes. Conservation across refinement interfaces is ensured through flux evaluation over individual sub-faces. Time advancement employs an explicit TVB Runge-Kutta method \cite{Shu1988} with adaptive time-step control. Thermophysical properties are evaluated using CHEMKIN polynomials. Molecular transport is treated using a mixture-averaged formulation incorporating the Soret and Dufour effects \cite{Yang2010}. Hydrogen-air chemistry is represented by the skeletal mechanism of Burke et al.~\cite{Burke2012}, comprising 9 species and 23 reversible reactions.

\begin{figure}[ht]
\centering
\includegraphics[width=0.85\columnwidth]{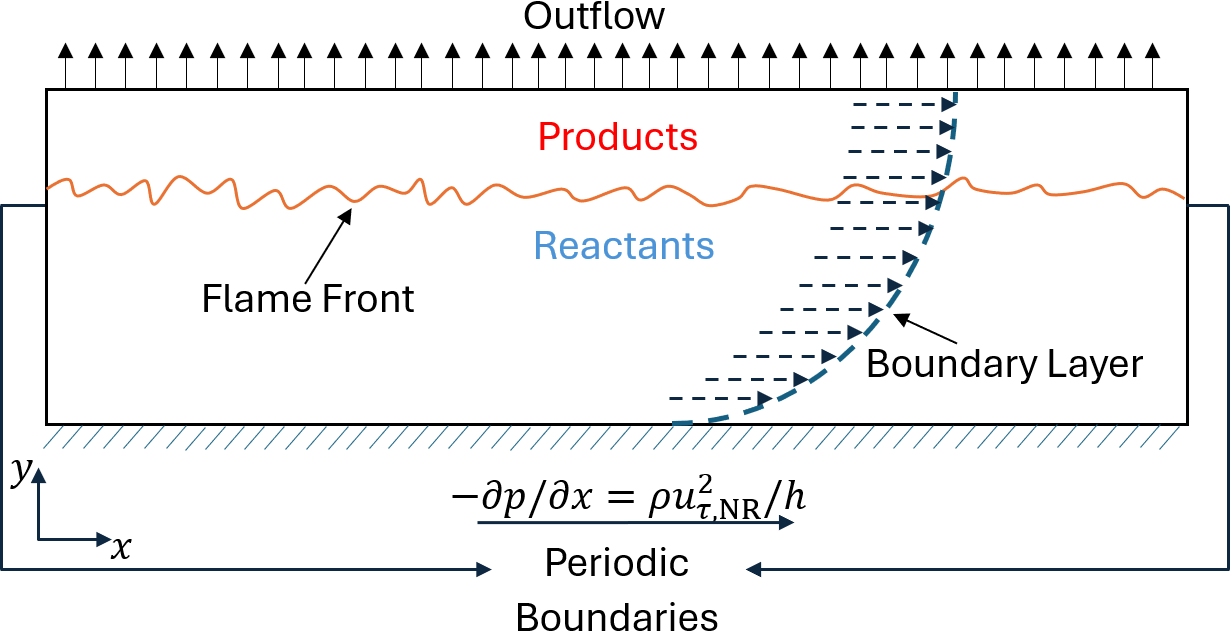}
\vspace{1pt}
\caption{Sketch of the 2-D computational domain.}
\label{fig:config}
\end{figure}

The configuration consists of a 2D laminar boundary-layer flow into which a lean premixed hydrogen-air flame ($\phi=0.4$) propagates in the wall-normal direction (Fig.~\ref{fig:config}). The computational domain extends over $5h\times1.36h$ in the streamwise ($x$) and wall-normal ($y$) directions, respectively, where $h$ is the half-height of the reference fully developed laminar channel flow. Unlike conventional head-on quenching configurations with initially quiescent reactants, this configuration accounts for the interaction of intrinsic flame instabilities with near-wall velocity gradients and associated convective transport during flame propagation and quenching.

The reference non-reacting ($\mathrm{NR}$) laminar flow is characterised by a friction Reynolds number of $Re_{\tau}=\rho_w u_{\tau}h/\mu_w=75$, where $\rho_w$ and $\mu_w$ are the density and dynamic viscosity at the wall, respectively, and $u_{\tau}=\sqrt{|\tau_w|/\rho_w}$ is the friction velocity, with $\tau_w=\mu_w\left.\partial u/\partial y\right|_w$ denoting the wall shear stress. Maintaining $S_L/u_{\tau,\mathrm{NR}}=2$, where $S_L$ is the unstretched laminar burning velocity, ensures that the ratio of the flame propagation and friction velocity scales remains fixed across all cases. Consequently, the physical domain dimensions vary with the reactant properties and $S_L$. The operating conditions and corresponding values of $S_L$, $\delta_{th}$ and $h/\delta_{th}$ are summarised in Table~\ref{tab:flame_properties}, where $\delta_{th}=(T_{ad}-T_R)/\max|\nabla T|$ is the thermal flame thickness, and $T_{ad}$ and $T_R$ are the adiabatic flame and reactant temperatures, respectively. Subsequent variations in wall shear stress are outcomes of FWI.

\begin{table}[ht!] \footnotesize
\caption{Unstretched laminar flame properties and normalised reference channel half-height for the cases investigated.}
\centering
{\setlength{\tabcolsep}{5pt}
\begin{tabular}{@{}ccccc@{}}
\hline
$p$ (bar) & $T_R$ (K) & $S_L$ (m/s) & $\delta_{th}$ ($\mu$m) & $h/\delta_{th}$ \\
\hline
1  & 300 & 0.20 & 669  & 20.48 \\
1  & 450 & 0.69 & 504  & 16.08 \\
2  & 300 & 0.13 & 429  & 24.26 \\
2  & 450 & 0.49  & 269  & 20.89 \\
10 & 700 & 1.06 & 39.4 & 28.16 \\
20 & 700 & 0.56 & 30.2 & 34.20 \\
40 & 700 & 0.25 & 28.4 & 41.54 \\
\hline
\end{tabular}}
\label{tab:flame_properties}
\end{table}

The streamwise velocity field is initialised using the analytical solution for fully developed laminar channel flow over $0\leq y/h\leq1.36$. The initial thermochemical field corresponds to a freely propagating, unstretched 1D laminar flame centred at $y/h=0.85$, with reactants between the flame and the wall and products extending towards the outflow boundary (Fig.~\ref{fig:config}). The flame is initially perturbed following Al-Kassar et al.~\cite{Kassar2024} to facilitate the development of intrinsic flame instabilities. Periodic boundary conditions are imposed in the streamwise direction, with the flow driven by an imposed density-dependent pressure gradient given by $-\partial p/\partial x=\rho u_{\tau,\mathrm{NR}}^{2}/h$. A stationary, no-slip, chemically inert isothermal wall ($T_w=T_R$) and an outflow boundary are imposed at $y=0$ and $y=1.36h$, respectively, following Lodato et al.~\cite{Lodato2008}. The configuration accounts for the coupled evolution of the momentum and thermal boundary layers during flame propagation and quenching, including the associated convective transport. For comparison, 1D head-on quenching (HOQ) simulations are performed for all conditions listed in Table~\ref{tab:flame_properties}.

The flame is identified using the reaction progress variable $c=(Y_{\mathrm{H}_2}-Y_{\mathrm{H}_2,R}(\xi))/(Y_{\mathrm{H}_2,P}(\xi)-Y_{\mathrm{H}_2,R}(\xi))$ \cite{Young2025}, where $Y_{\mathrm{H}_2,R}(\xi)$ and $Y_{\mathrm{H}_2,P}(\xi)$ are the reactant and product hydrogen mass fractions at the local mixture fraction $\xi$, respectively. Following Bilger~\cite{Bilger1980}, $\xi=(\beta-\beta_O)/(\beta_f-\beta_O)$, where $\beta=2Y_C/W_C+0.5Y_H/W_H-Y_O/W_O$, $\beta_f=1/W_{\mathrm{H}_2}$ and $\beta_O=-Y_{O\infty}/W_O$. Here, $Y_{O\infty}$ is the elemental oxygen mass fraction in the pure oxidiser stream, and $Y_\alpha$ and $W_\alpha$ denote the mass fraction and atomic or molecular mass of element or species $\alpha$, respectively. Seven levels of AMR are employed, with local mesh adaptation based on the maximum of the curvature-based refinement indicators for temperature, species mass fractions and the streamwise and wall-normal velocity components. This ensures at least 60 grid points across $\delta_{th}$ and wall-adjacent cell centres below $y^+=0.01$, where $y^+=\rho_w u_{\tau}y/\mu_w$ and the subscript $w$ denotes quantities at the wall.

\section{Results \& discussion} 
\begin{figure}[ht]
\centering
\includegraphics[width=0.6\columnwidth]{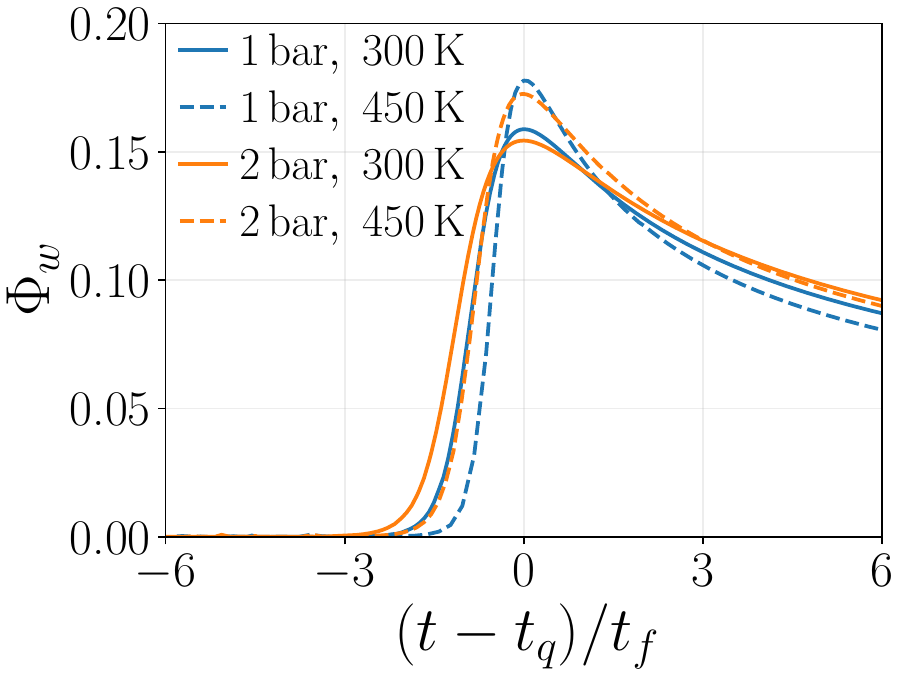}
\includegraphics[width=0.6\columnwidth]{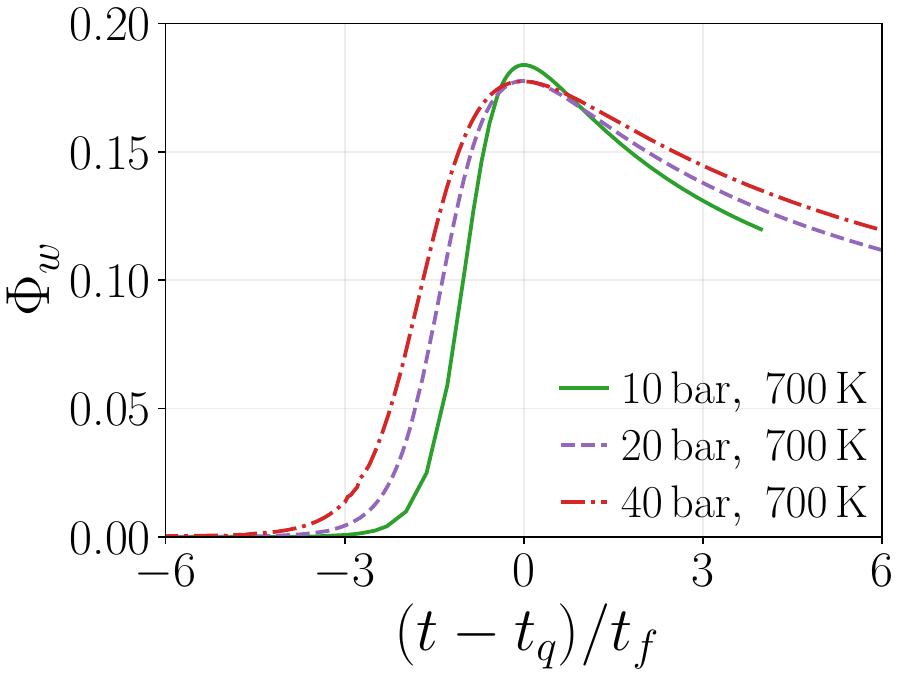}
\vspace{1pt}
\caption{Temporal evolution of the normalised wall heat flux $\Phi_w$ during 1D HOQ for different conditions.}
\label{fig:heat_flux_1D_HOQ}
\end{figure}

\begin{figure}[ht]
\centering
\includegraphics[width=0.8\columnwidth]{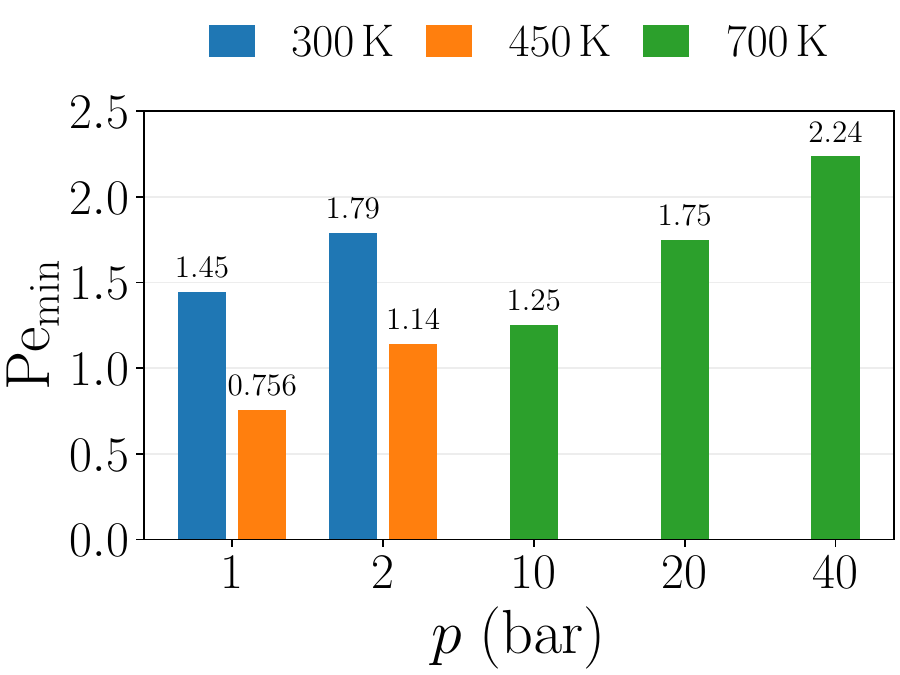}
\vspace{1pt}
\caption{Minimum quenching P\'eclet number $Pe_{\min}$ obtained from the 1D HOQ simulations for different conditions.}
\label{fig:Pe_min_1D_HOQ}
\end{figure}

\addvspace{8pt}
Figure~\ref{fig:heat_flux_1D_HOQ} shows the temporal evolution of the normalised wall heat flux, $\Phi_w=|q_w|/[\rho_R S_L c_{p_R}(T_{ad}-T_R)]$, during 1D HOQ, where $q_w=-\lambda_w\partial T/\partial y|_w$, $\lambda_w$ is the thermal conductivity at the wall and $\rho_R$ and $c_{p_R}$ are the reactant density and specific heat capacity at constant pressure, respectively. Here, $t_q$ denotes the instant of maximum $|q_w|$ and $t_f=\delta_{th}/S_L$ is the characteristic flame time. Figure~\ref{fig:Pe_min_1D_HOQ} shows the minimum quenching Péclet number, $Pe_{\min}=d_{\min}/\delta_{th}$, where $d_{\min}$ is the minimum wall-normal distance between the wall and the location of maximum volumetric heat release rate during quenching. Increasing $T_R$ from 300 to 450 K at constant pressure increases peak $\Phi_w$ and decreases $Pe_{\min}$, whereas increasing pressure at constant $T_R$ marginally reduces peak $\Phi_w$, broadens its temporal profile through an earlier rise and slower decay, and substantially increases $Pe_{\min}$. At $T_R=700$ K, $Pe_{\min}$ increases from 1.25 to 2.24 between 10 and 40 bar due to an increase in $d_{\min}$ and reduction in $\delta_{th}$.

The increase in $Pe_{\min}$ with pressure can be attributed to competition between chain branching (H + O$_2$ $\rightarrow$ O + OH) and pressure-dependent HO$_2$ formation (H + O$_2$ (+M) $\rightarrow$ HO$_2$ (+M)) \cite{Rieth2023}, with subsequent radical removal through HO$_2$ + OH $\rightarrow$ H$_2$O + O$_2$. At $T_R=700$ K, increasing pressure from 10 to 40 bar raises the temperature at which the forward rates of the competing reactions become equal in the fresh mixture from 1249 to 1474 K, while $T_{ad}$ remains approximately 1772 K. The effective Zel'dovich number, $Ze=2(T_{ad}-T_R)\mathrm{d}\ln(\rho_R S_L)/\mathrm{d}T_{ad}$, evaluated through nitrogen dilution \cite{Berger2022}, increases from 9.7 to 16.3, indicating increased thermal sensitivity. Furthermore, the ratio of the forward rates of HO$_2$ formation to chain branching at the location of maximum heat release rate at $Pe_{\min}$ increases from 0.78 to 1.45. These observations suggest that flames at elevated pressures are more susceptible to wall heat losses and consequently quench farther from the wall.
\vspace{-10pt}

The conductive scaling $|q_w|\sim\lambda_w(T_{ad}-T_R)/(\delta_{th}Pe_{\min})$ yields $\Phi_{w,\max}\sim\lambda_w/(\rho_R S_L c_{p_R}\delta_{th}Pe_{\min})$. Since $\lambda_w$ and $c_{p_R}$ remain practically unchanged and the reduction in $S_L$ largely compensates for the increase in $\rho_R$, the reduction in $\delta_{th}$ partly offsets the increase in $Pe_{\min}$, explaining the weak pressure dependence of peak $\Phi_w$. The increase in $Pe_{\min}$ and marginal reduction in peak $\Phi_w$ with pressure are qualitatively consistent with Schneider et al.~\cite{Schneider2025a}, who, however, reported decreasing physical quenching distances and increasing dimensional peak wall heat fluxes with pressure at $\phi=0.5$ and $T_R=700$ K. The stronger pressure dependence of $S_L$ and $Ze$ for the leaner flames considered here suggests that their increased susceptibility to chemical weakening due to wall heat losses outweighs the effects of flame thinning.

\begin{figure*}[!t]
\centering
\includegraphics[width=0.477\textwidth]{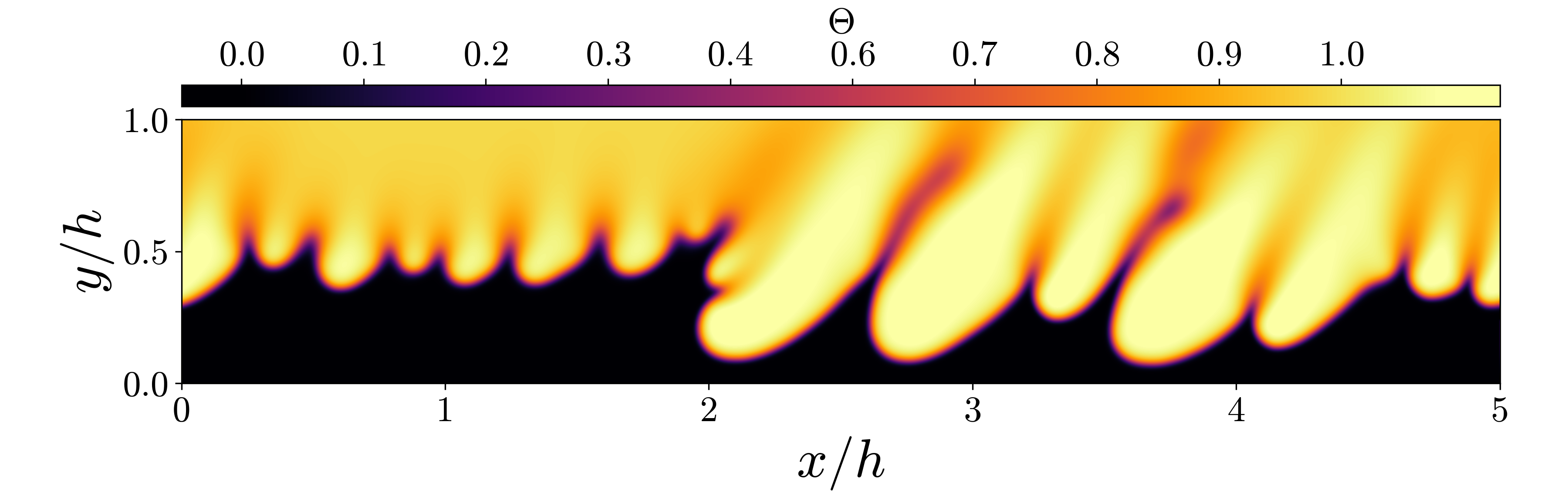}\hspace{-0.35cm}
\includegraphics[width=0.477\textwidth]{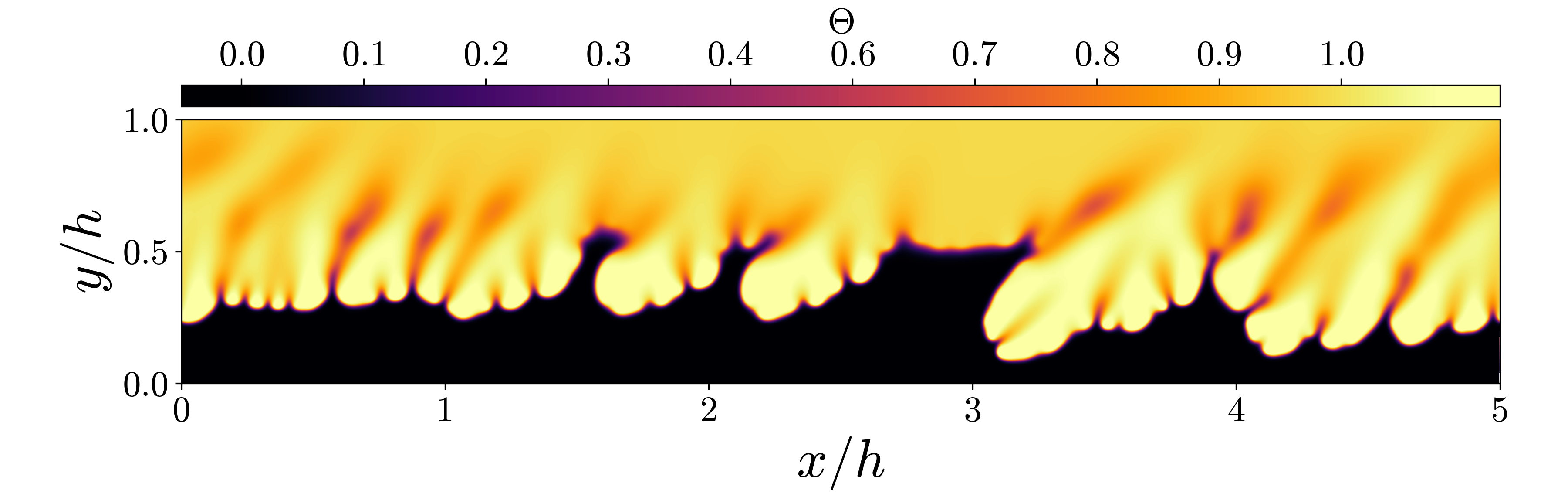}

\includegraphics[width=0.48\textwidth]{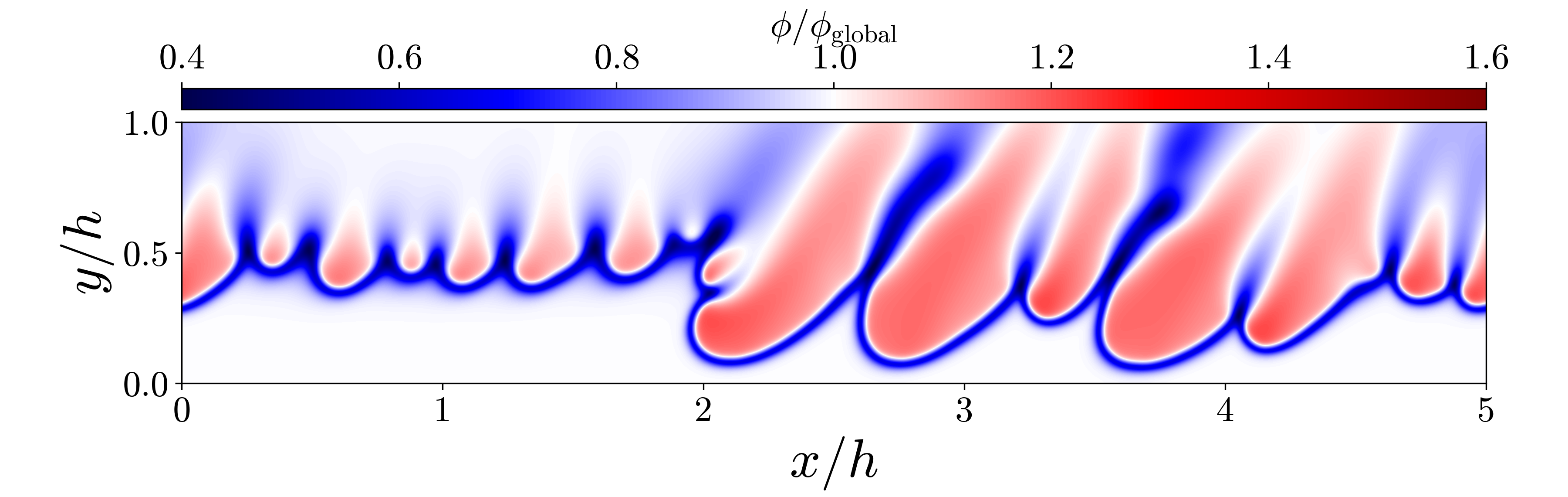}\hspace{-0.35cm}
\includegraphics[width=0.48\textwidth]{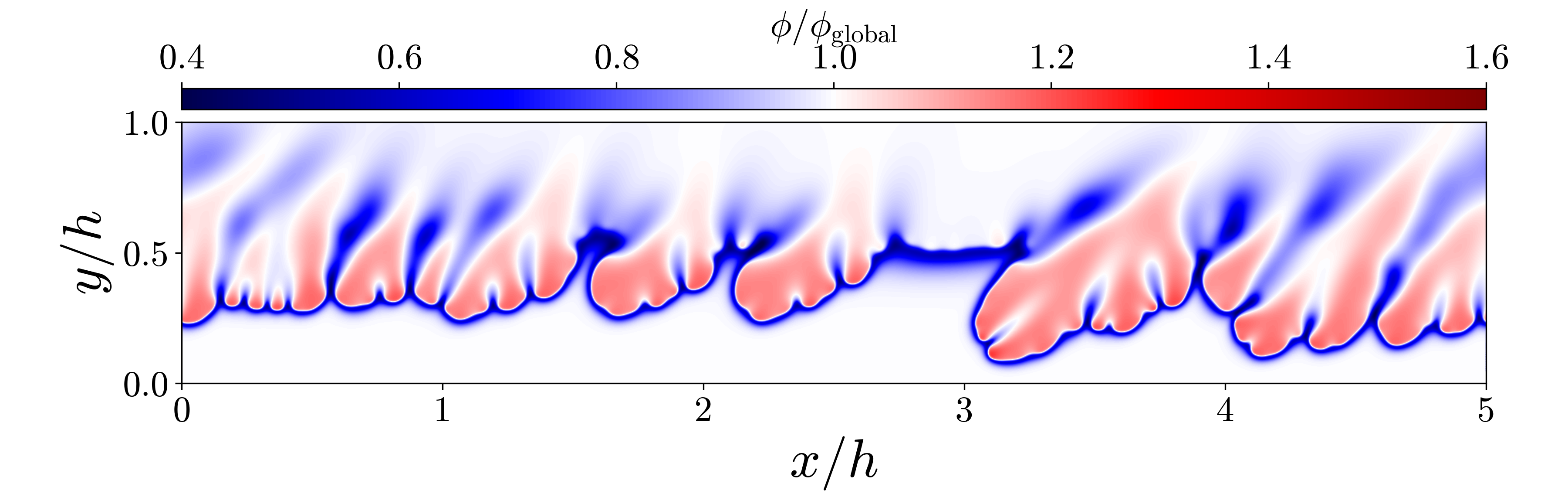}

\includegraphics[width=0.445\textwidth]{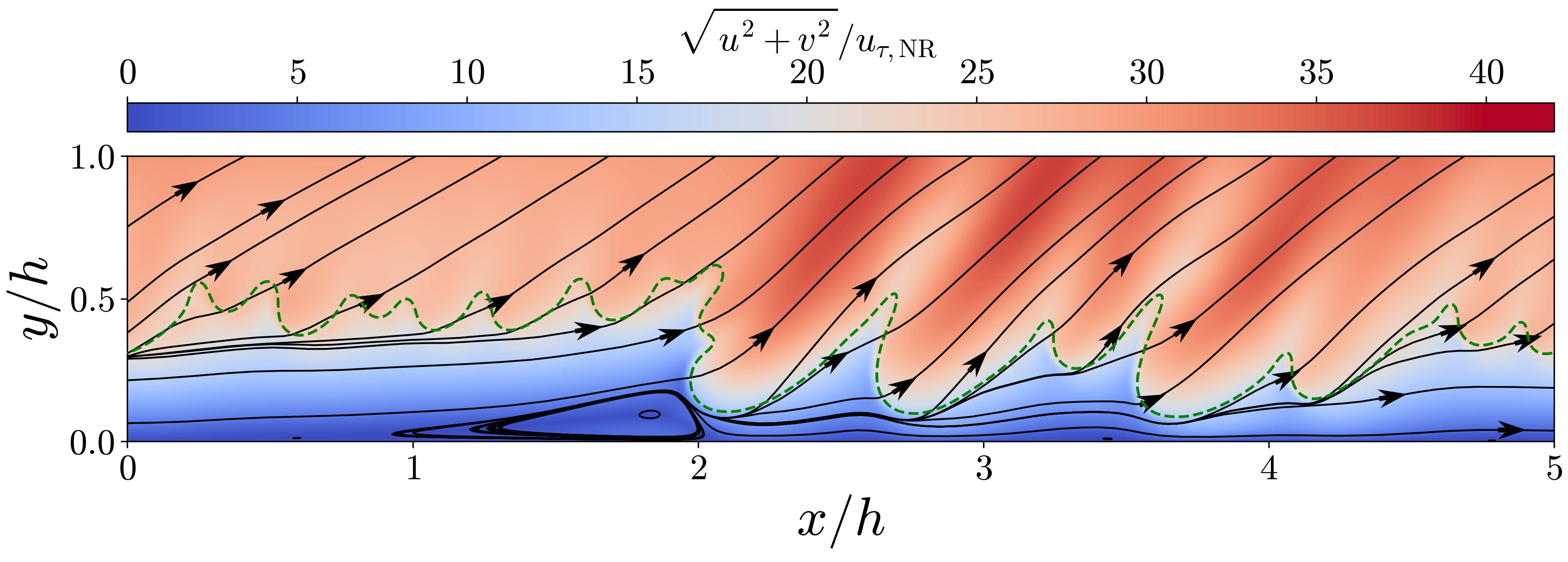}\hspace{0.1cm}
\includegraphics[width=0.445\textwidth]{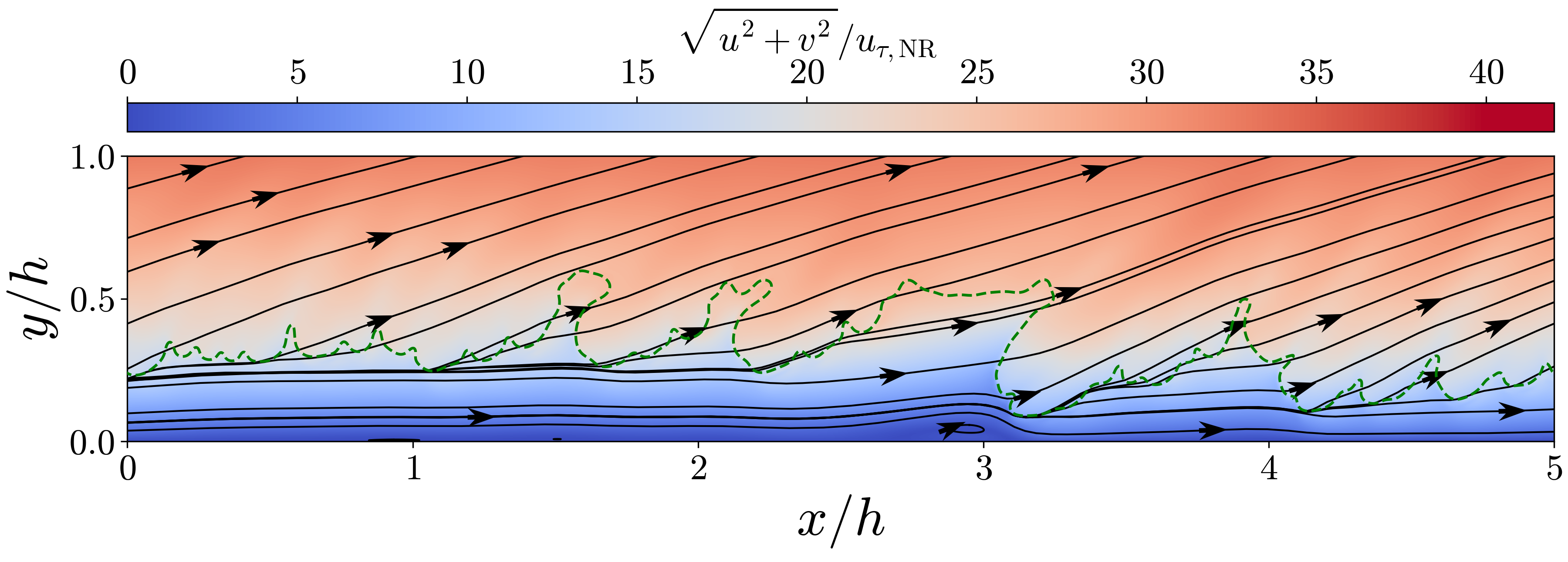}

\caption{Instantaneous distributions of normalised temperature ($\Theta$) (top), local equivalence ratio ($\phi/\phi_{\mathrm{global}}$) (middle) and velocity magnitude ($\sqrt{u^2+v^2}/u_{\tau,\mathrm{NR}}$) (bottom) during FWI at $p=1$ bar, $T_R=300$ K (left) and $p=40$ bar, $T_R=700$ K (right). Black streamlines and green dashed $c=0.9$ isolines are superimposed on the velocity magnitude contours.}
\label{fig:2D_FWI_evolution}
\end{figure*}

The evolution of the flame and flow fields during 2D FWI is illustrated in Fig.~\ref{fig:2D_FWI_evolution} for the cases at 1 bar (300 K) and 40 bar (700 K), where $\Theta=(T-T_R)/(T_{ad}-T_R)$, $\phi=\xi(1-\xi_{st})/[\xi_{st}(1-\xi)]$, where $\xi_{st}$ is the stoichiometric mixture fraction. Thermodiffusive instabilities give rise to cellular structures of varying sizes, with larger cells penetrating farther into the reactants and exhibiting superadiabatic temperatures due to local mixture enrichment, whereas substantial fuel depletion occurs near the cusps. Similar structures were reported for freely propagating flames \cite{Berger2022} and FWI \cite{Schneider2025}, with local reactivity enhancement significantly influencing quenching distances and wall heat fluxes \cite{Schneider2025}. In the present configuration, however, differential convection of flame elements arising from the wall-normal gradient in streamwise velocity introduces asymmetry in the cellular structures, as evidenced by the inclination of larger cells and the temperature and equivalence ratio distributions in the products.

\begin{figure*}[!t]
\centering
\includegraphics[width=0.37\textwidth]{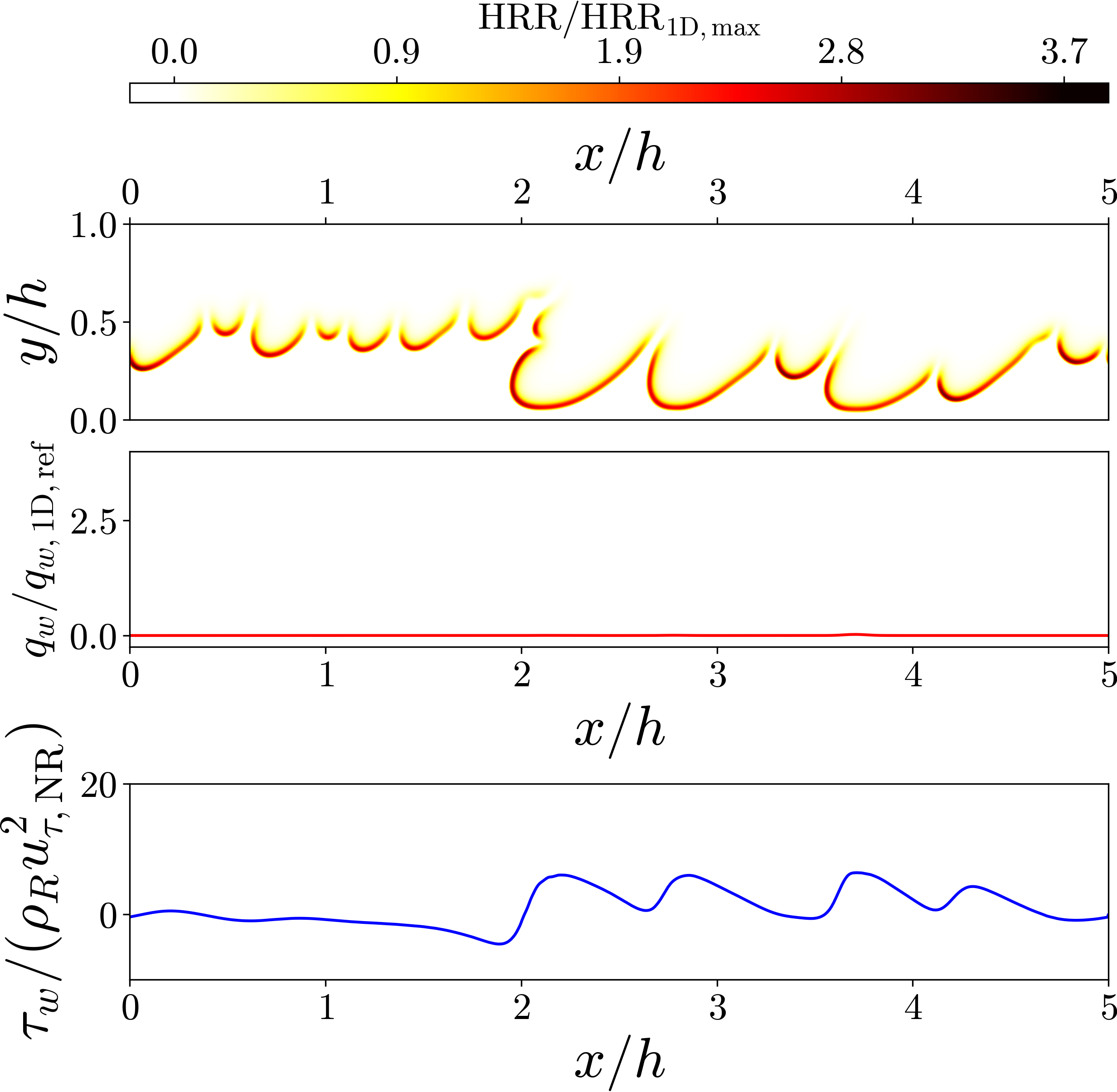}\hspace{1cm}
\includegraphics[width=0.37\textwidth]{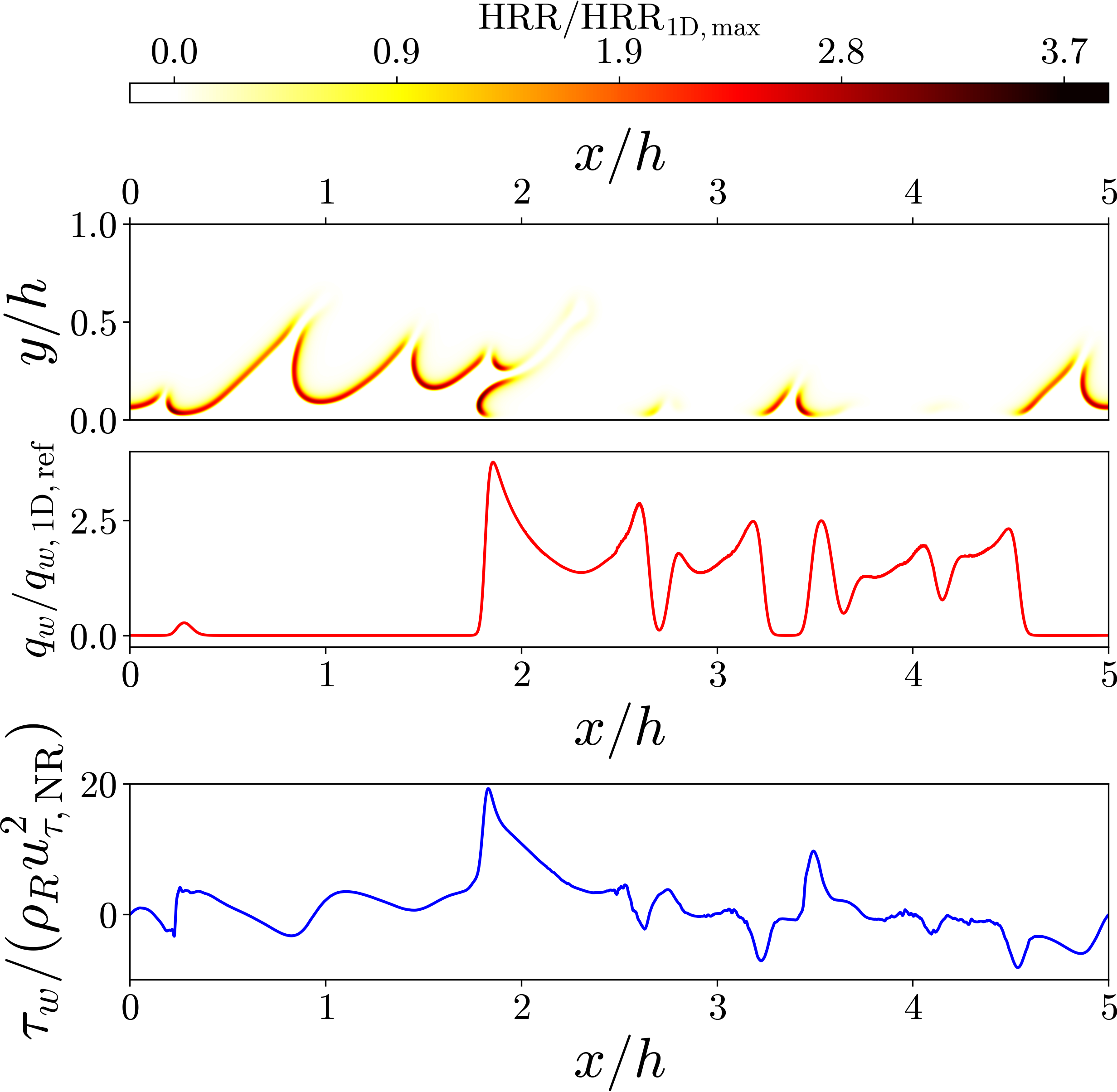}
\caption{Instantaneous distributions of volumetric heat release rate (top row) and the corresponding streamwise variations of normalised wall heat flux (middle row) and normalised wall shear stress (bottom row) before (left column) and during (right column) flame quenching for the case at $p=1$ bar and $T_R=300$ K.}
\label{fig:2D_FWI_tau_w_q_w_1bar}
\end{figure*}

The flame also significantly modifies the near-wall flow field. Thermal expansion accelerates the flow in the local flame-normal direction, introducing wall-normal velocity and reducing streamwise velocity through momentum redistribution, as previously observed for unity Lewis number flames \cite{Ahmed2023a}. For thermodiffusively unstable flames, however, the extent of this redistribution depends on the size and orientation of the flame fingers. Local recirculation regions develop between the flame and the wall before quenching, and flashback occurs as individual flame fingers propagate upstream into low-velocity regions of the boundary layer (Fig.~\ref{fig:2D_FWI_evolution}). Flow reversal ahead of the flame fingers is consistent with previous observations of boundary-layer flashback of hydrogen-rich flames \cite{Gruber2012,Ahmed2019c}, where it was attributed to flame-induced adverse pressure gradients. At 40 bar and 700 K, the cellular structures are considerably smaller relative to $h$, with less pronounced local streamline deflections. The resulting coupled evolution of the momentum and thermal boundary layers influences the quenching distance and spatiotemporal variations of wall heat flux and wall shear stress.

The modification of near-wall flow and thermal fields during FWI is illustrated for the case at 1 bar and 300 K in Fig.~\ref{fig:2D_FWI_tau_w_q_w_1bar}. The wall heat flux and wall shear stress are normalised by the corresponding 1D HOQ maximum wall heat flux and $\rho_R u_{\tau,\mathrm{NR}}^2$, respectively. Prior to quenching (left column), substantial spatial variations in $\tau_w$, including negative values, occur despite negligible wall heat flux, demonstrating that momentum boundary-layer modification precedes appreciable thermal boundary-layer development. During quenching (right column), the local wall heat flux reaches approximately 3.7 times the 1D HOQ maximum at $x/h\approx1.85$, accompanied by increased wall shear stress. However, enhanced wall heat flux also occurs in regions of negative wall shear stress and persists where the local heat release rate is considerably diminished, consistent with the transient thermal response observed during 1D HOQ. These observations motivate a statistical analysis of wall heat flux and wall shear stress relative to the local instant of maximum wall heat flux.

\begin{figure*}[!t]
\centering \includegraphics[width=0.65\textwidth]{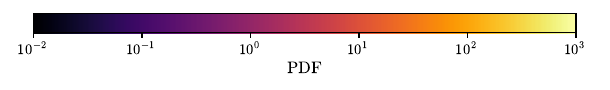}\\
\centering
\includegraphics[width=0.19\textwidth]{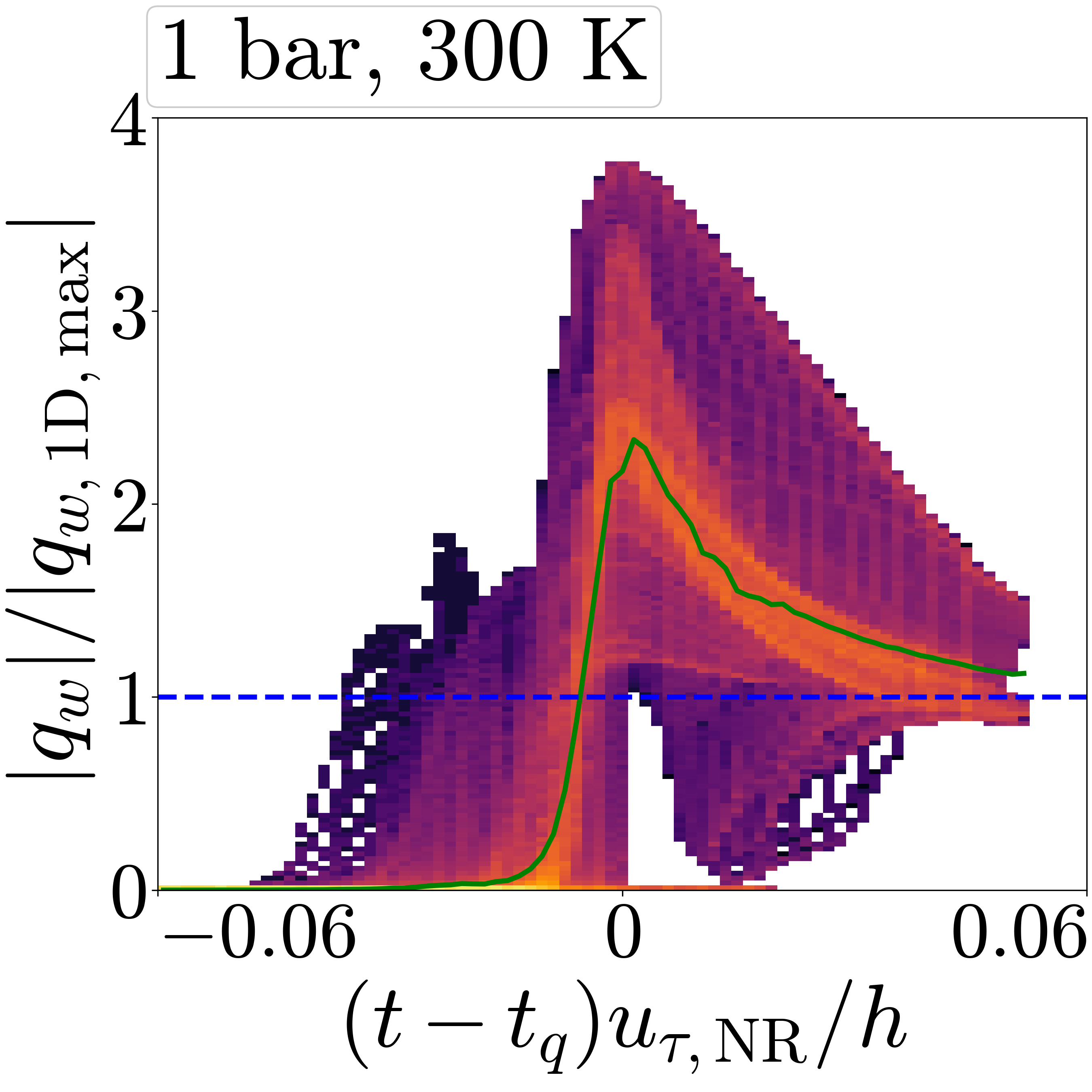}
\includegraphics[width=0.19\textwidth]{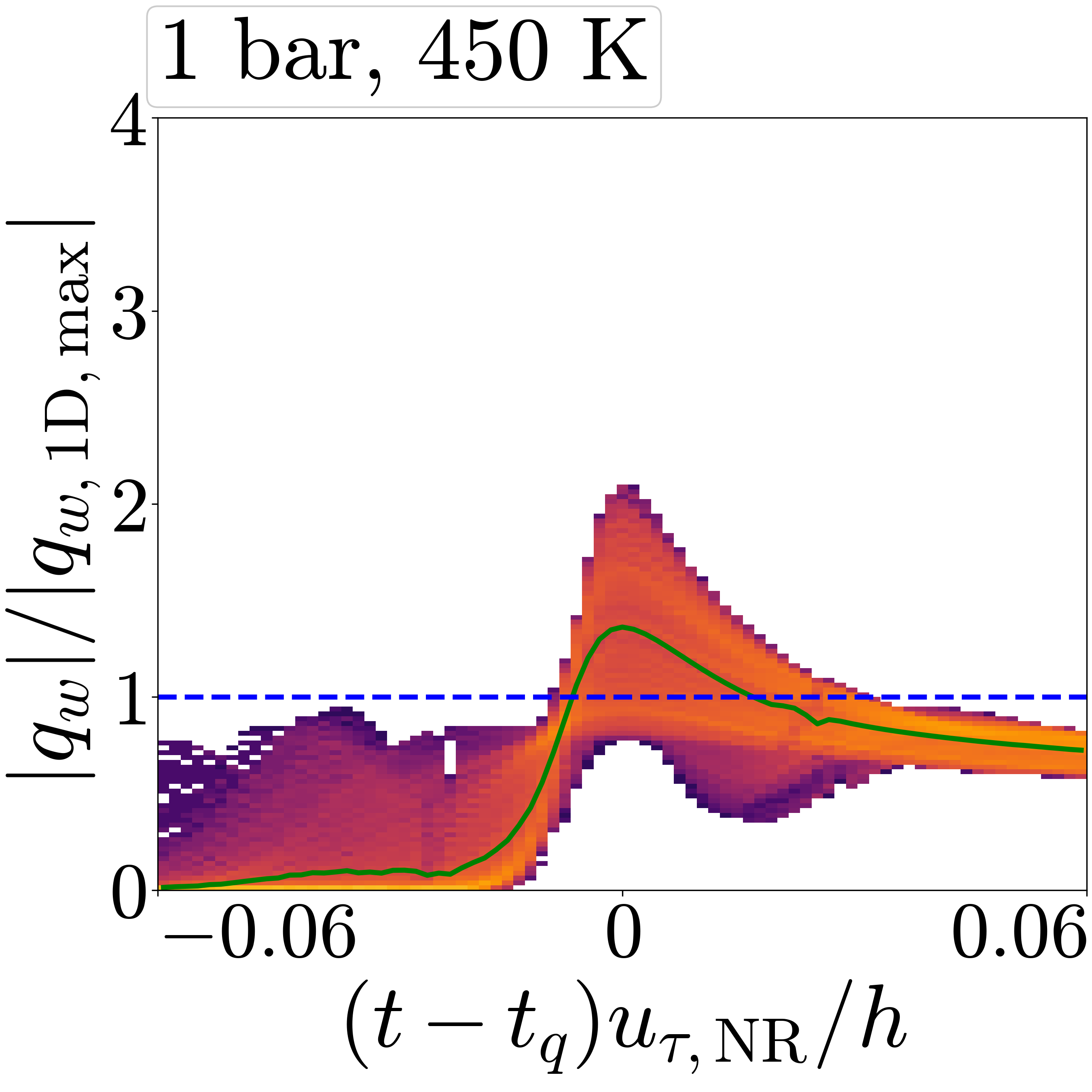}
\includegraphics[width=0.19\textwidth]{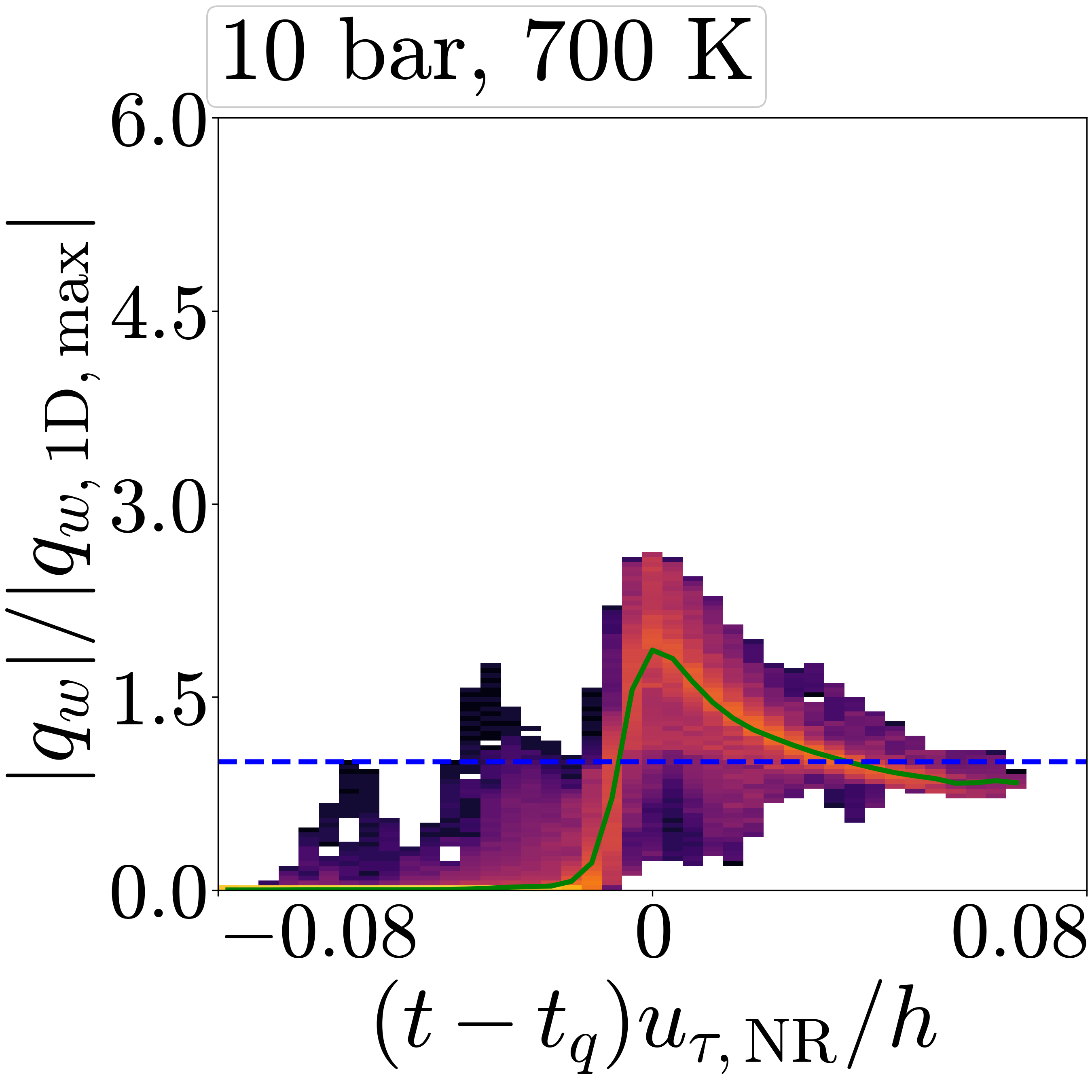}
\includegraphics[width=0.19\textwidth]{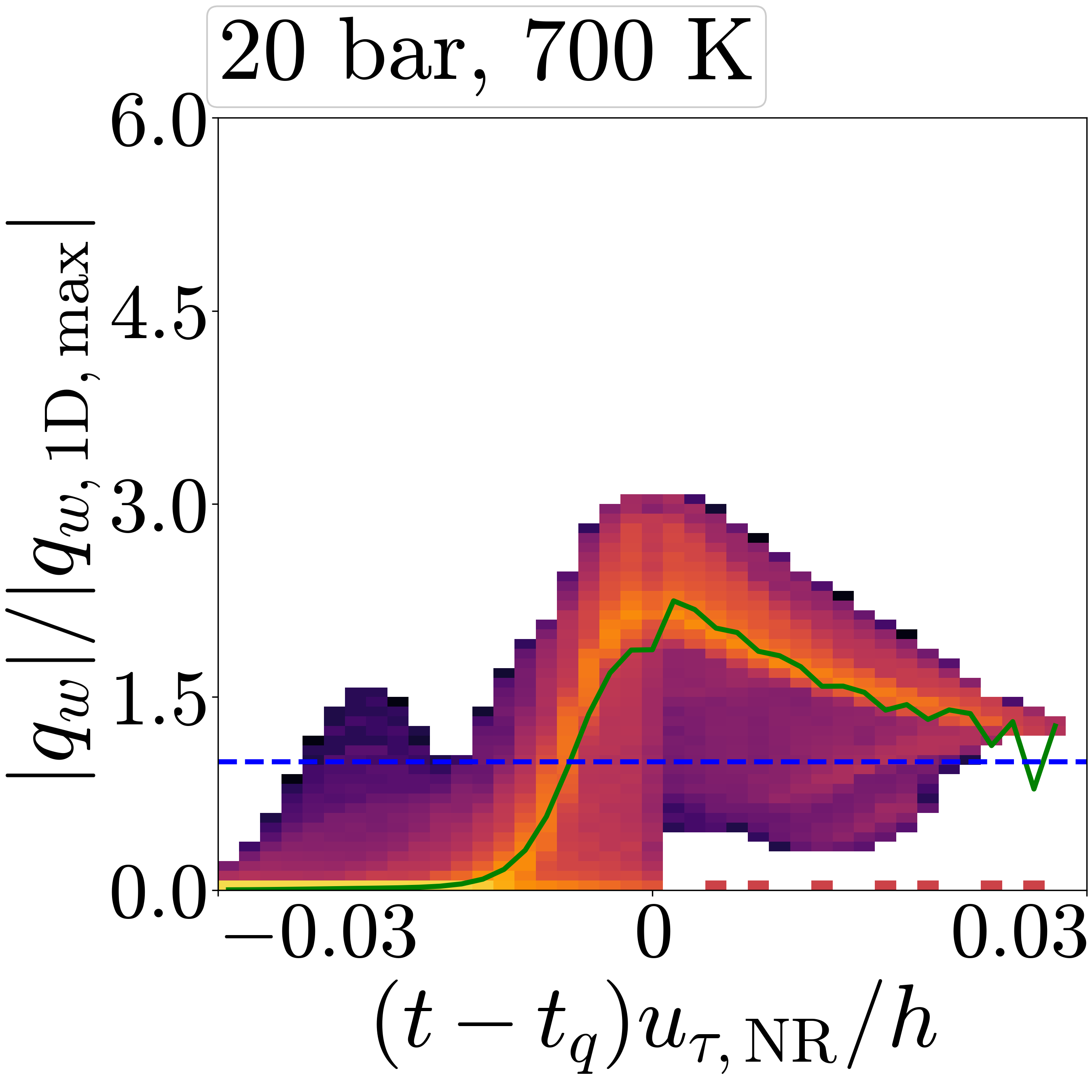}
\includegraphics[width=0.19\textwidth]{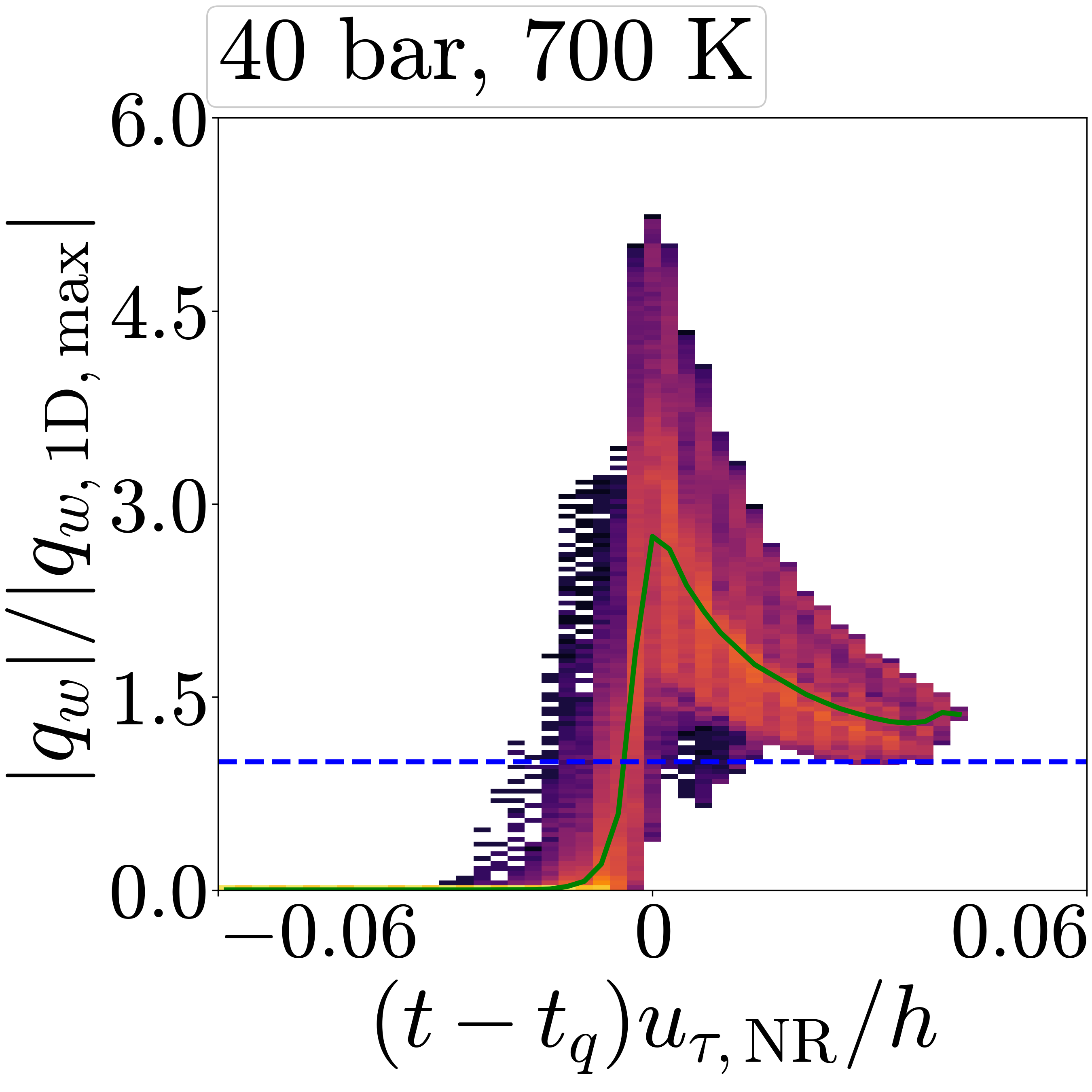}
\caption{PDFs of the normalised wall heat flux magnitude as a function of time for different reference pressures and reactant temperatures. Solid green lines: conditional means; dashed blue lines: 1D HOQ maxima.}
\label{fig:2D_PDF_qW}
\end{figure*}

\begin{figure*}[!t]
\centering \includegraphics[width=0.65\textwidth]{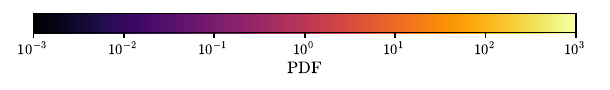}\\
\centering
\includegraphics[width=0.19\textwidth]{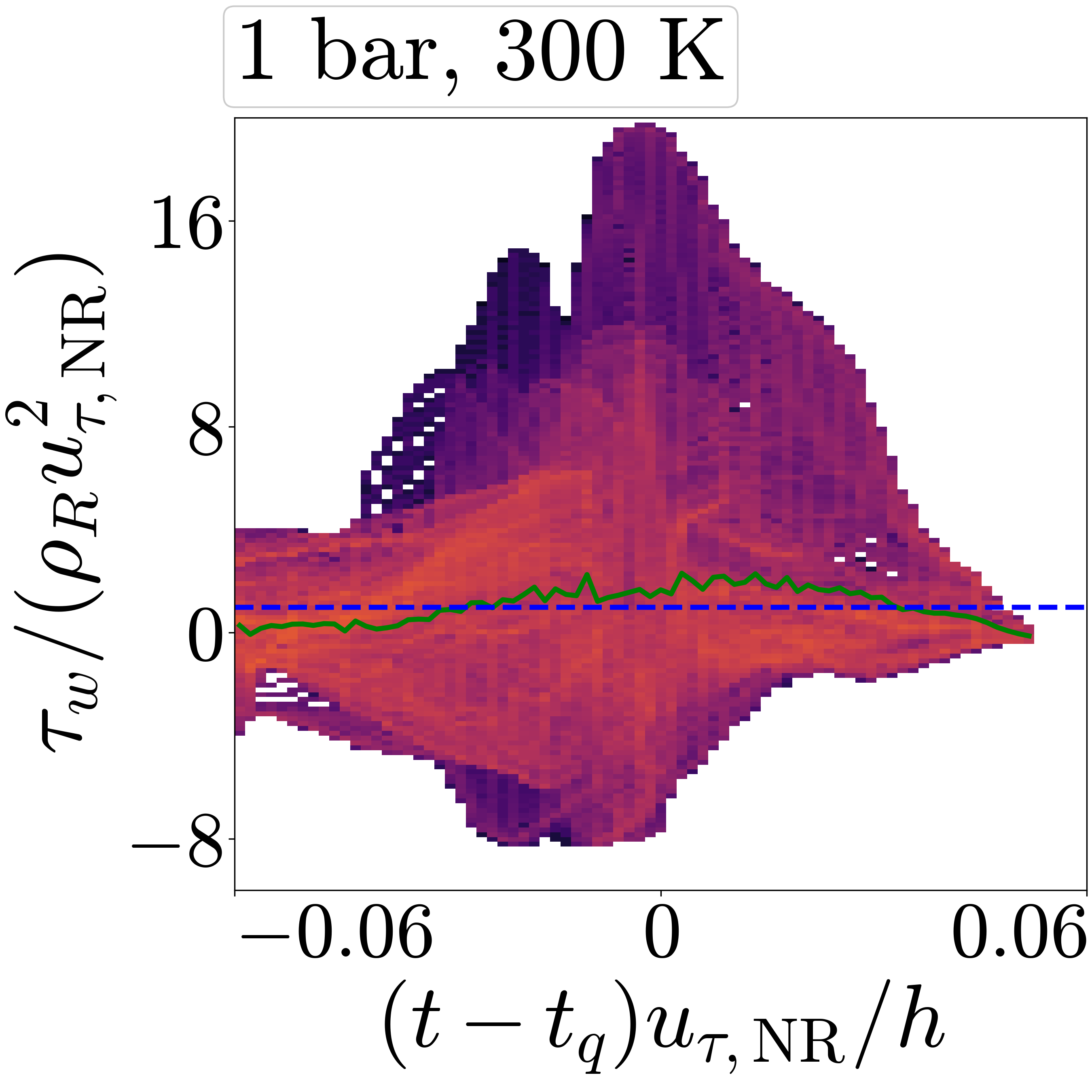}
\includegraphics[width=0.19\textwidth]{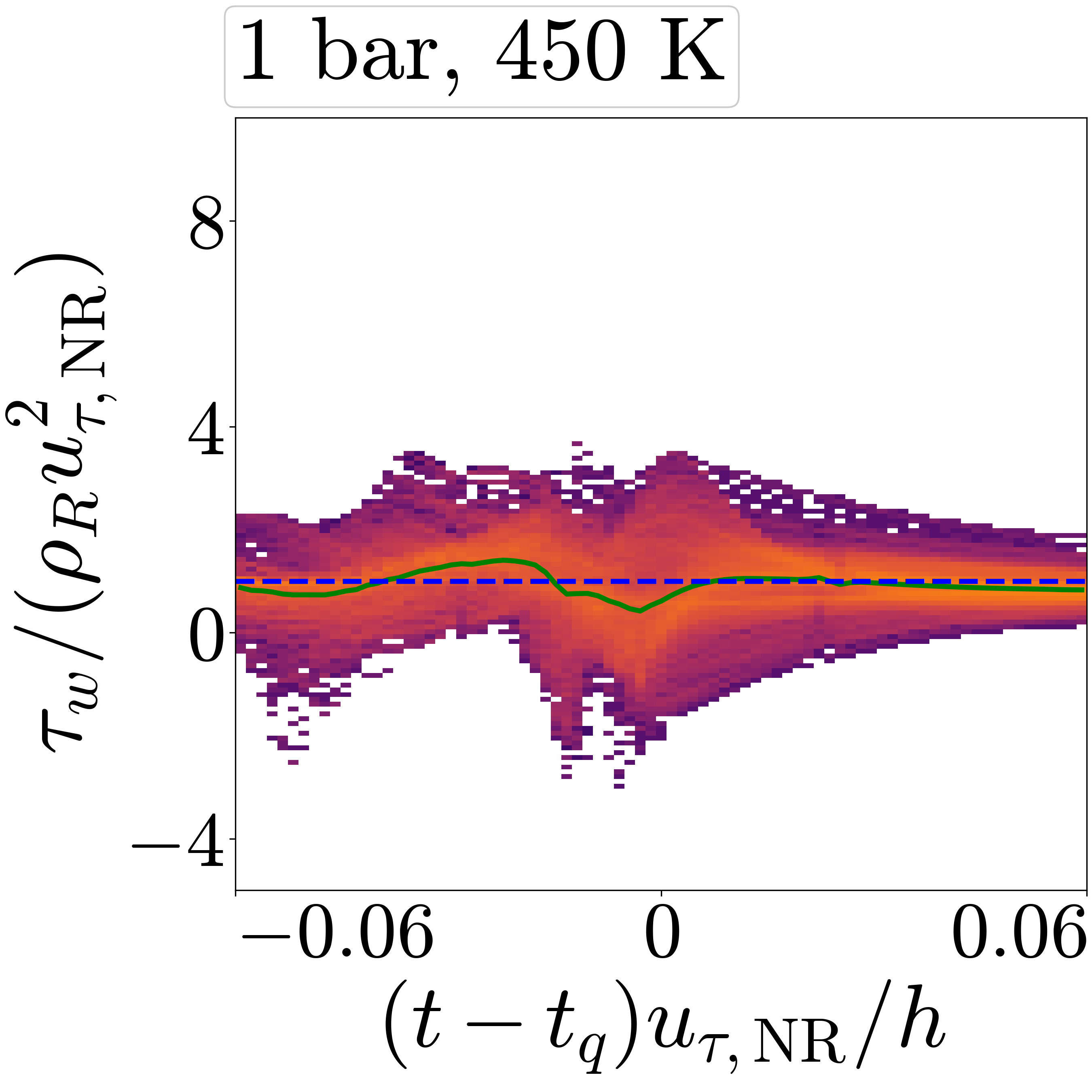}
\includegraphics[width=0.19\textwidth]{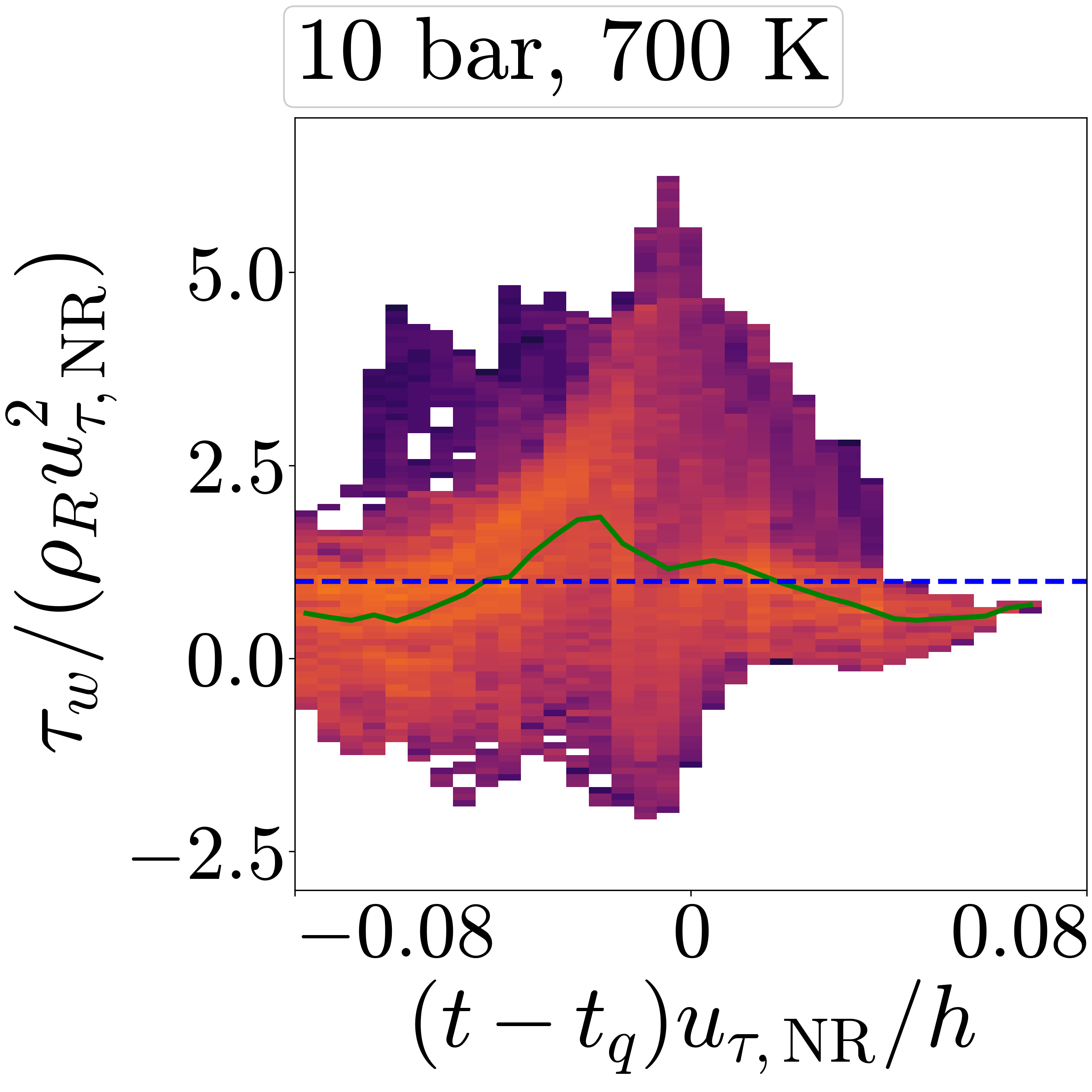}
\includegraphics[width=0.19\textwidth]{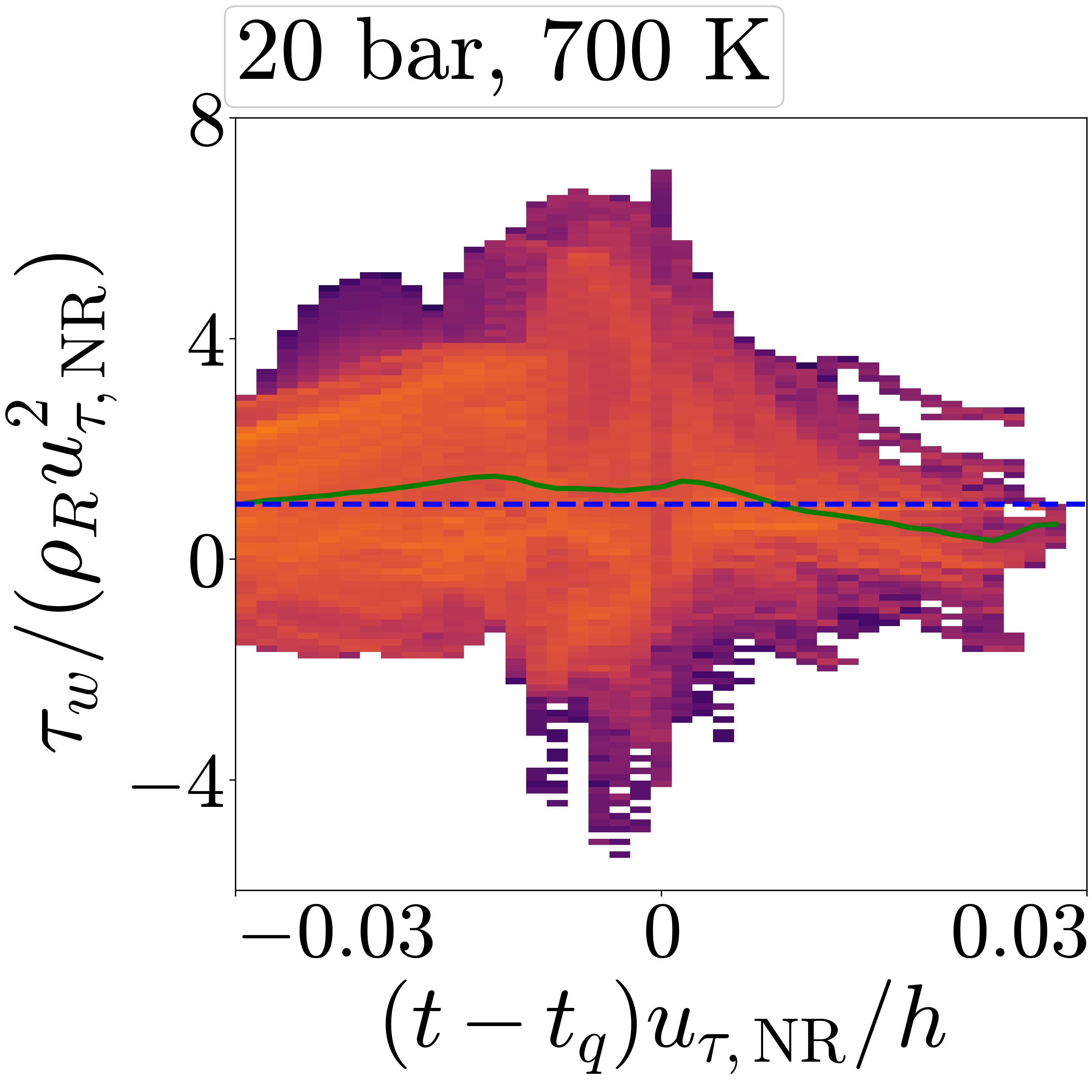}
\includegraphics[width=0.19\textwidth]{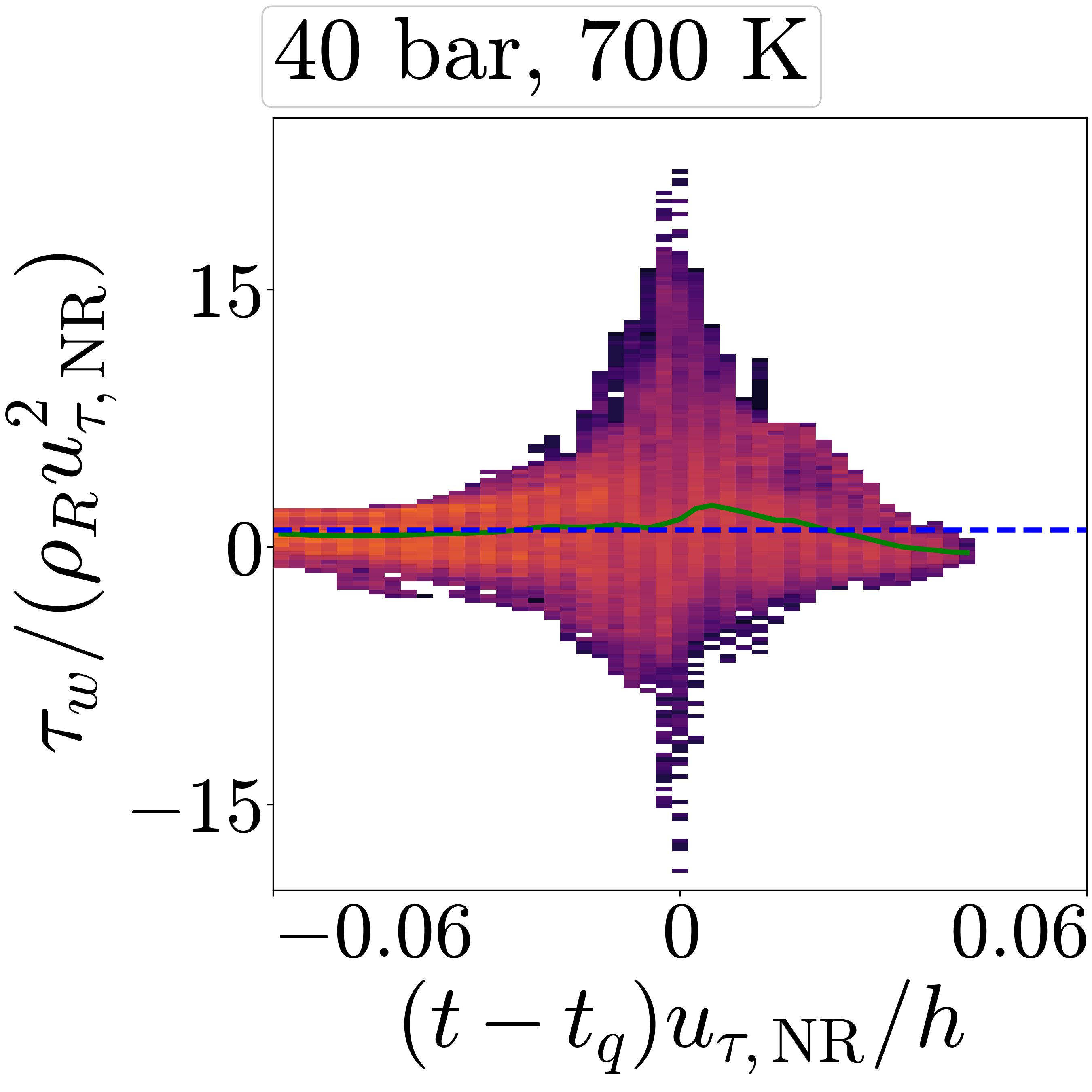}
\caption{PDFs of the normalised wall shear stress as a function of time for different reference pressures and reactant temperatures. Solid green lines: conditional means; dashed blue lines: non-reacting reference values.}
\label{fig:2D_PDF_tau_W}
\end{figure*}

The temporal evolution of wall heat flux and wall shear stress during FWI is examined statistically in Figs.~\ref{fig:2D_PDF_qW} and ~\ref{fig:2D_PDF_tau_W}. The PDFs of both wall heat flux and wall shear stress at 2 bar are omitted as they exhibit similar trends to those at 1 bar. To account for differences in local quenching times, the time histories of $|q_w|$ at uniformly spaced streamwise locations are considered relative to the instant of maximum local wall heat flux, $t_q(x)$. The PDFs of $|q_w|/q_{w,\max}^{\mathrm{1D}}$, where $q_{w,\max}^{\mathrm{1D}}$ is the corresponding 1D HOQ maximum wall heat flux magnitude, are evaluated as a function of $(t-t_q(x))u_{\tau,\mathrm{NR}}/h$, using the reference hydrodynamic timescale $h/u_{\tau,\mathrm{NR}}$ to facilitate analysis of both boundary layers. The conditional mean increases rapidly towards its peak at $t=t_q(x)$, representing the mean of the local maxima, and decreases more gradually following quenching due to continued heat transfer from the products. The considerable spread of the PDFs near $t=t_q(x)$ is consistent with Schneider et al.~\cite{Schneider2025}, who associated lower and higher wall heat fluxes with local fuel depletion in negatively curved flame regions and enrichment in positively curved regions, respectively. They also attributed appreciable wall heat flux outside the main distribution to successive quenching events. Similar features are observed here, with appreciable wall heat flux preceding the local maximum. However, streamwise convection of flame structures and hot products, together with local flashback, means that the thermal history at a given wall location is not necessarily associated with the quenching of a single flame element.

At 1 and 2 bar, increasing $T_R$ from 300 to 450 K reduces both the peak conditional mean and the spread of the normalised wall heat flux distribution. Conversely, increasing pressure at $T_R=450$ K increases both quantities. Similar behaviour is observed at $T_R=700$ K, where increasing pressure from 10 to 40 bar increases the peak conditional mean, with local wall heat fluxes exceeding five times the corresponding 1D HOQ maximum at 40 bar. The conditional mean at 40 bar also remains above this maximum for a substantial part of the post-quenching period. These trends are qualitatively consistent with Schneider et al.~\cite{Schneider2025a}, who related the increasing magnitude and variability of wall heat flux to the intensification of thermodiffusive instabilities with increasing pressure and decreasing reactant temperature. Local hydrogen enrichment due to preferential diffusion leads to superadiabatic temperatures (Fig.~\ref{fig:2D_FWI_evolution}), which can sustain steeper wall-normal temperature gradients during FWI. Despite the increasing susceptibility of unstretched laminar flames to wall heat losses with pressure and the weak pressure dependence of peak wall heat flux during 1D HOQ at $T_R=700$ K, both the magnitude and variability of wall thermal loading increase substantially with pressure in 2D.

Unlike wall heat flux, wall shear stress exhibits considerable spatial variability well before $t=t_q(x)$ (Fig.~\ref{fig:2D_PDF_tau_W}), particularly at 1 bar and 300 K and at 10 and 20 bar with $T_R=700$ K. Negative values of $\tau_w$ prior to $t_q(x)$ are consistent with flow reversal ahead of the flame fingers. The conditional mean of $\tau_w$ peaks before $t_q(x)$ at 10 bar and 700 K but exhibits local minima near $t_q(x)$ at 1 and 2 bar with $T_R=450$ K, indicating that peak local wall heat flux does not necessarily coincide with enhanced wall shear stress. At 1 bar and 300 K, the distributions are asymmetric about the non-reacting reference value, with considerably larger positive than negative excursions. At 40 bar and 700 K, despite the relatively small flame cells compared with $h$, excursions of comparable magnitude in both directions reach approximately 20 times the non-reacting wall shear stress magnitude. These excursions are concentrated near $t_q(x)$, unlike the substantial deviations observed much earlier at 10 and 20 bar. Despite these local variations, the conditional mean remains relatively close to the non-reacting reference value, masking the extent of local flow acceleration and reversal induced by FWI. The progressive narrowing of the PDFs following quenching indicates gradual recovery of the momentum boundary layer.

\begin{figure}[ht]
\centering
\includegraphics[width=0.75\columnwidth]{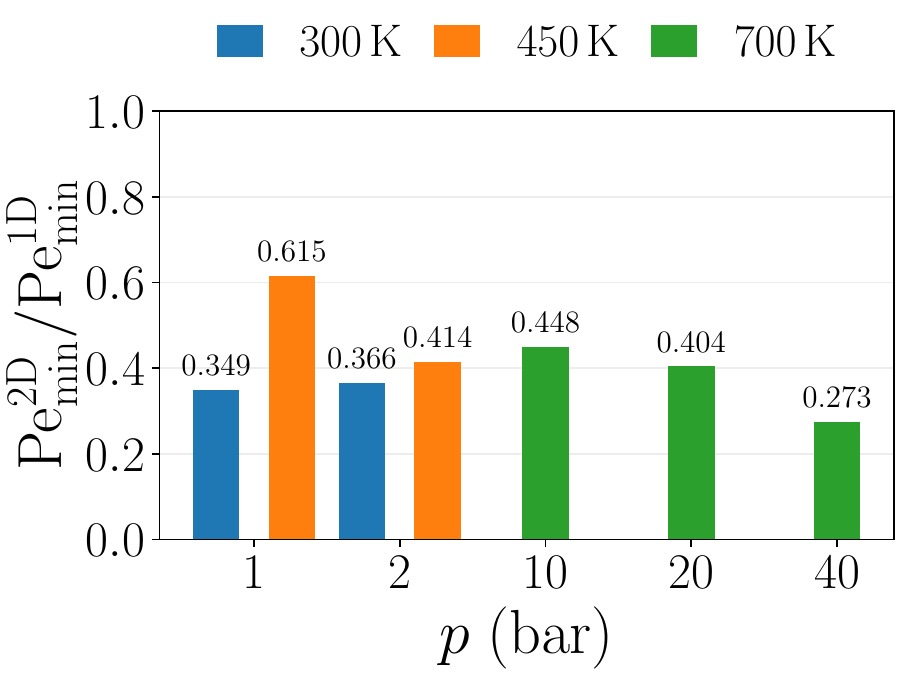}
\caption{Minimum P\'eclet numbers for 2D FWI normalised by the corresponding 1D HOQ values for different conditions.}
\label{fig:2D_FWI_Pe_min}
\end{figure}

The minimum quenching Péclet number in 2D is evaluated within streamwise intervals of width $\delta_{th}$ using the local heat release rate maxima closest to the wall and spatially averaged to obtain $Pe_{\min}^{\mathrm{2D}}$. The ratio $Pe_{\min}^{\mathrm{2D}}/Pe_{\min}^{\mathrm{1D}}$ is substantially smaller than unity for all conditions (Fig.~\ref{fig:2D_FWI_Pe_min}). At 1 bar, this ratio increases with $T_R$ from 300 to 450 K, whereas increasing pressure at $T_R=450$ K reduces it. At $T_R=700$ K, the ratio decreases with increasing pressure from 10 to 40 bar, with $Pe_{\min}^{\mathrm{2D}}$ remaining within 0.56--0.71 despite the substantial increase in $Pe_{\min}^{\mathrm{1D}}$. This suggests that local reactivity enhancement due to preferential diffusion counteracts the increased susceptibility to wall heat losses at elevated pressures observed during 1D HOQ. The smaller quenching distances are consistent with the enhanced wall heat fluxes observed in Fig.~\ref{fig:2D_PDF_qW}.
\vspace{-0.2cm}
\section{Summary \& Conclusions}\addvspace{6pt}
Direct numerical simulations of FWI of lean hydrogen-air flames ($\phi=0.4$) in laminar boundary layers have been performed at pressures of 1--40 bar and reactant temperatures of 300--700 K, with fixed reference non-reacting flow parameters of $Re_\tau=75$ and $S_L/u_{\tau,\mathrm{NR}}=2$. The corresponding 1D HOQ simulations reveal increased susceptibility to wall heat losses at elevated pressures as $\mathrm{HO_2}$ formation increasingly competes with chain branching, resulting in larger $Pe_{\min}$ but only marginally lower peak normalised wall heat fluxes. Local reactivity enhancement due to preferential diffusion in 2D counteracts this increased susceptibility, with reductions in $Pe_{\min}$ and enhancements in wall heat flux relative to 1D HOQ generally becoming more pronounced with increasing pressure and decreasing reactant temperature. These findings extend those of Schneider et al.~\cite{Schneider2025a} to boundary-layer flows at pressures up to 40 bar, highlighting the limitations of FWI models relying on uncorrected 1D values of $Pe_{\min}$.

The interaction of thermodiffusively unstable flames with the boundary-layer flow leads to asymmetric cellular structures, local flow reversal and flashback, with substantial modifications of the momentum boundary layer preceding appreciable wall heating. At 40 bar and 700 K, local wall heat fluxes exceed five times the corresponding 1D HOQ maximum, while positive and negative wall shear stress excursions reach approximately 20 times the non-reacting reference magnitude. Despite these excursions, the conditional mean wall shear stress remains relatively close to its non-reacting value, highlighting the importance of  local variations in both momentum and thermal boundary layers during FWI.
\acknowledgement{Acknowledgments} \addvspace{6pt}
UA acknowledges the financial support provided by the EPSRC (Grants: EP/Y017951/1). RSC was supported by the EPSRC (Grants: EP/P022286/1).

\footnotesize
\baselineskip 9pt

\clearpage
\thispagestyle{empty}
\bibliographystyle{proci}
\bibliography{library.bib}

\newpage

\small
\baselineskip 10pt


\end{document}